\documentclass[aps,prl,reprint,superscriptaddress,longbibliography,bibnotes]{revtex4-2}
\usepackage{graphicx}
\DeclareUnicodeCharacter{2217}{\ensuremath{\ast}}

\pdfoutput=1
\usepackage[utf8]{inputenc}
\usepackage[english]{babel}
\usepackage[T1]{fontenc}
\usepackage{amsmath}

\usepackage{tikz}
\usepackage{bm,amsfonts}

\usepackage{xcolor}
\definecolor{linkblue}{HTML}{0057B8}
\usepackage[colorlinks=true,linktocpage=true]{hyperref}
\hypersetup{allcolors=linkblue}

\usepackage[noend,noline,ruled,linesnumbered]{algorithm2e}
\usepackage{amssymb}
\usepackage{soul}
\usepackage{wasysym}
\usepackage{float}

\newtheorem{theorem}{Theorem}
\newtheorem{lemma}{Lemma}
\newtheorem{corollary}{Corollary}
\newtheorem{proposition}{Proposition}

\begin{document}

\title{SimplexFlow: Efficient Quantum Measurements at Scale}
\author{Qi Camm Huang}
\thanks{These authors contributed equally to this work.}
\affiliation{Department of Physics, National University of Singapore, Singapore 117551}
\affiliation{Centre for Quantum Technologies, National University of Singapore, Singapore 117543}

\author{Tianyi Li}
\thanks{These authors contributed equally to this work.}
\affiliation{Center on Frontiers of Computing Studies, School of Computer Science, Peking University, Beijing 100871, China}

\author{Bujiao Wu}
\affiliation{International Quantum Academy, Shenzhen 518048, China}

\author{Xiao Yuan}
\affiliation{Center on Frontiers of Computing Studies, School of Computer Science, Peking University, Beijing 100871, China}

\begin{abstract}
Efficient extraction of physical information from quantum systems is essential for realizing quantum advantage, yet estimating complex observables, such as molecular Hamiltonians, can incur prohibitive sampling costs. Despite substantial progress in reducing these costs, the required quantum resources remain considerable, while the classical optimization of measurement strategies can become challenging even for systems of a few tens of qubits. Here, we develop a scalable framework that addresses this dual challenge by formulating observable estimation as a resource allocation problem. Exploiting the structure of an estimation error bound and the information shared among compatible observables, we introduce \textit{SimplexFlow}, an algorithm that determines how to allocate a fixed measurement budget to improve estimation precision. Our framework further provides a rigorous state-agnostic certificate quantifying the deviation from optimality within a given collection of measurement settings. Numerical benchmarks on molecular Hamiltonians demonstrate improved sampling efficiency over state-of-the-art approaches and, importantly, establish the scalability of our method to a system of 100 qubits involving 8.7 million Pauli terms. By simultaneously addressing quantum sampling costs and classical optimization challenges, our work provides a scalable route toward efficient information extraction and the realization of practical quantum advantage.
\end{abstract}

\maketitle

\textit{Introduction.}---Realizing quantum advantage in solving scientifically relevant problems requires not only efficient preparation and manipulation of quantum states, but also efficient extraction of physical information from them. Quantum measurements are essential for determining molecular energies in quantum chemistry~\cite{mcardle_quantum_2020,huggins_efficient_2021} and probing correlations and emergent phenomena in quantum many-body systems~\cite{huang_predicting_2020,elben_randomized_2023}. However, extracting such information with high precision can be extremely resource-intensive. This challenge is particularly pronounced in quantum chemistry, where resolving subtle energy differences requires millihartree precision~\cite{cao_quantum_2019}, while an electronic Hamiltonian with \(n\) spin orbitals can contain \(\mathcal{O}(n^4)\) Pauli terms~\cite{verteletskyi_measurement_2020,patel_quantum_2025}. As many of these terms cannot be measured simultaneously, estimating the energy of a large molecule may require an enormous number of repeated state preparations~\cite{huggins_efficient_2021}. Even if the underlying quantum state can be prepared efficiently, the cost of extracting its physical properties may outweigh the computational gains offered by quantum algorithms~\cite{gonthier_measurements_2022}.

Substantial progress has been made in reducing sampling costs by extracting information about multiple observables from individual shots~\cite{huang_predicting_2020, gresch_guaranteed_2025}. Commuting-group approaches utilize the compatibility of Pauli observables through local rotations or entangling operations~\cite{verteletskyi_measurement_2020,yen_measuring_2020,crawford_efficient_2021, yen_cartan_2021}, while classical-shadow approaches improve sampling efficiency through tailored distributions~\cite{hadfield_lbcs_2022,hadfield_adaptive_2021,hillmich_decision_2021,zhang_composite_2023} and deterministic schedules~\cite{huang_efficient_2021}. Further improvements exploit overlapping groups~\cite{wu_overlapped_2023,rowland_overlapped_2026,huidobro_binary_2026}, optimized shot allocation~\cite{li_resource-optimized_2025,jorgensen_variance_2026,zhao_expanding_2026}, and statistical information about the underlying state~\cite{yen_deterministic_2023,choi_ghost_2022,shlosberg_adaptive_2023,gresch_empirical_2025}. Despite these advances, reaching millihartree precision in a recent \(30\)-qubit \(\mathrm{CO}_2\) ground-state benchmark still required on the order of \(10^8\) shots with single-qubit Pauli measurements~\cite{murta_fast_2026}. At such budgets, choosing measurement settings shot by shot can itself become a classical bottleneck~\cite{zhang_composite_2023,dutt_practical_2023}. When an observable can be accessed through multiple measurement settings, their shot allocations become coupled, giving rise to a challenging optimization problem~\cite{li_resource-optimized_2025,jorgensen_variance_2026,zhao_expanding_2026}. Indeed, even when the measurement settings are fixed, optimally allocating a finite number of shots among them can be NP-hard~\cite{lu_joint_2026}. The central challenge is thus to develop a classically scalable optimization procedure with rigorous performance guarantees.

\begin{figure}[!t]
    \centering
    \includegraphics[width=1.0\linewidth]{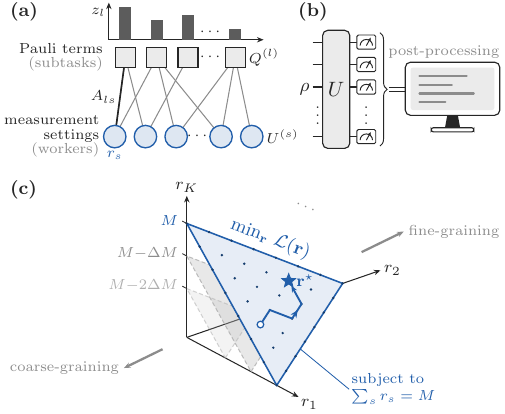}
    \caption{(a)~Bipartite graph representation of the resource allocation problem. The total resource available to the $l$th subtask is $z_l=\sum_s A_{ls}r_s$, where $A_{ls}$ specifies the connectivity between subtask $l$ and worker $s$. (b)~A measurement setting consists of a unitary rotation $U$ followed by computational basis measurement. (c)~Reallocating shots at a fixed budget $M$ is equivalent to moving on a discrete \textit{strategy simplex}.}
    \label{fig:concept}
\end{figure}

In this work, we develop a scalable and certifiable framework for quantum measurement optimization by formulating it as a resource allocation problem. Making use of a subtask--worker picture [Fig.~\ref{fig:concept}(a)] capturing the coupling of target observables and available measurement settings, we introduce \textit{SimplexFlow}, an algorithm that efficiently allocates shots according to their marginal gains. Based on the optimality conditions of the corresponding convex optimization problem, we derive a rigorous certificate of near-optimality for discrete shot allocations with respect to a state-agnostic estimation error bound. We further show how the same certificate can be used to obtain sharper precision guarantees given prior knowledge of the estimator variance. Numerical benchmarks on molecular ground states show that \textit{SimplexFlow} can substantially reduce sampling costs compared with existing approaches. Remarkably, \textit{SimplexFlow} also scales to molecular Hamiltonians up to 100 qubits, enabling optimization for up to 8.7 million Pauli terms.

\textit{Setup.}---Given $M$ independent copies of an unknown $n$-qubit state $\rho$, our goal is to estimate $\langle H\rangle_\rho:=\mathrm{Tr}(\rho H)$ with high precision. We write $H=\sum_{l=1}^L\alpha_l Q^{(l)}$, where $Q^{(l)}\in\{I,X,Y,Z\}^{\otimes n}$ are distinct Pauli strings and $\alpha_l$ are nonzero real coefficients. We always omit the identity term because it contributes a known constant shift.

Hence, the estimation of each Pauli term $\langle Q^{(l)}\rangle_\rho$ constitutes a subtask, with a weight set by $|\alpha_l|$. A single measurement setup acts as a \textit{worker} that can carry out several compatible subtasks at once [Fig.~\ref{fig:concept}(a)]. Therefore, with a fixed budget of $M$ measurement shots, assigning shots to workers turns measurement design into a resource allocation problem~\cite{pentico_assignment_2007}.

To formalize the above, we define a \textit{measurement setting} to be a unitary rotation $U$ applied to $\rho$ before measuring in the computational basis [Fig.~\ref{fig:concept}(b)]. The outcome $b$ occurs with probability $p(b|U)=\langle b|U\rho U^\dagger|b\rangle$ and defines a \textit{classical snapshot} $\hat\sigma_{U,b}=U^\dagger|b\rangle\langle b|U$. We say that $Q^{(l)}$ is \textit{hit} by $U$ if it is diagonalized by $U$, denoted by $Q^{(l)}\triangleright U$. In such cases, $\mathrm{Tr}(\hat\sigma_{U,b}Q^{(l)})=\langle b|UQ^{(l)}U^\dagger|b\rangle$ is an unbiased estimator of $\langle Q^{(l)}\rangle_\rho$ (see Appendix~\ref{app:stat-shadow}).

Let $\mathcal U=\{U^{(s)}\}_{s=1}^K$ be a collection of available settings. Before conducting measurements, we choose a \textit{strategy} $(\mathcal U,\mathbf r)$ that assigns $r_s$ shots to setting $U^{(s)}$ subject to
\begin{equation}
    \label{eq:OR-setup}
    \sum_{s=1}^K r_s=M,\quad r_s\in\mathbb Z_{\geq0},\quad
    z_l=\sum_{s=1}^K A_{ls}r_s\ge 1,
\end{equation}
where $z_l$ counts the shots that hit $Q^{(l)}$, and the adjacency matrix $A$ between subtasks and workers [Fig.~\ref{fig:concept}(a)] has $A_{ls}=1$ if $Q^{(l)}\triangleright U^{(s)}$ and $A_{ls}=0$ otherwise. We always require that the measurement strategy allows every term to be hit at least once ($z_l \ge 1$)~\footnote{Indeed, if a term is \textit{not} hit at all, we cannot give an unbiased estimation to it. This further requires that every term can be hit by at least one setting from $\mathcal{U}$}.

Suppose $b^{(s,r)}$ is the outcome of the $r$th shot in setting $U^{(s)}$, define the single-shot estimator $\hat\mu^{(s,r)}(Q^{(l)})=A_{ls}\langle b^{(s,r)}|U^{(s)}Q^{(l)}U^{(s)\dagger}|b^{(s,r)}\rangle$. This quantity is $\pm1$ for a hit and zero otherwise. Averaging over the $z_l$ hits from all settings~\cite{huang_efficient_2021,gresch_guaranteed_2025} gives
\begin{equation}
    \label{eq:estimator-def}
    \hat\nu=\sum_{l=1}^L\hat\nu_l,\quad
    \hat\nu_l=\frac{\alpha_l}{z_l}\sum_{s=1}^K\sum_{r=1}^{r_s}\hat\mu^{(s,r)}(Q^{(l)}),
\end{equation}
which satisfies $\mathbb E[\hat\nu]=\langle H\rangle_\rho$ for any $\rho$. Since a single shot can be used to estimate different terms, the estimators $\hat\nu_l$ can be correlated with each other~\cite{chandramouli_covering_2026}. For each $\hat\nu_l$, however, the $z_l$ hits come from independent shots, so the standard deviation of $\hat\nu_l$ is at most $|\alpha_l|/\sqrt{z_l}$. Therefore, the root-mean-square (RMS) error has a state-agnostic bound $\sqrt{\mathrm{Var}_\rho[\hat\nu]}\le \mathcal{L}(\mathbf{r}):=\sum_l|\alpha_l|/\sqrt{z_l}$. Furthermore, by grouping contributions by individual shots, Hoeffding's inequality~\cite{hoeffding_probability_1963} provides an error bound that $|\hat\nu - \langle H\rangle_\rho|\le \sqrt{2\log(2/\delta)}\mathcal{L}(\mathbf{r})$ with probability at least $(1-\delta)$, independently of $\rho$ (see Appendix~\ref{app:bounds-and-norms}). This motivates us to design strategies that minimize $\mathcal{L}(\mathbf{r})$ as a loss function, which intuitively favors more hits $z_l$ to the terms $Q^{(l)}$ with larger weights $|\alpha_l|$~\cite{gresch_guaranteed_2025,murta_fast_2026, lu_joint_2026}.

\textit{Convex optimization.}---Although $\mathbf{r}$ takes integer values, it is helpful to identify each allocation with a point $\boldsymbol\gamma=\mathbf r/M$ on the $(K-1)$-dimensional \textit{strategy simplex} $\Delta_\infty^{\mathcal U}=\{\boldsymbol\gamma\geq0\mid\sum_s\gamma_s=1\}$ [Fig.~\ref{fig:concept}(c)]. The fraction of shots that hit $Q^{(l)}$ is thus $\zeta_l=\sum_s A_{ls}\gamma_s$. Allowing $\boldsymbol\gamma$ to vary continuously, we now aim to minimize the rescaled loss function $\widetilde{\mathcal L}=\sqrt M\,\mathcal L$ over the strategy simplex,
\begin{equation}
    \label{eq:continuous-optimization-problem}
    \min_{\boldsymbol\gamma\in\Delta_\infty^{\mathcal U}}\widetilde{\mathcal L}(\boldsymbol\gamma),\quad
    \widetilde{\mathcal L}(\boldsymbol\gamma)=\sum_{l=1}^L\frac{|\alpha_l|}{\sqrt{\zeta_l}} .
\end{equation}
This continuous problem is independent of $M$. Since the rescaled loss $\widetilde{\mathcal{L}}$ is strictly convex in the hit fractions $\boldsymbol\zeta$, it is convex in $\boldsymbol\gamma$ as well. Hence, this is now a convex optimization with constraints $\sum_s\gamma_s = 1$ and $\gamma_s \ge 0$. By introducing a Lagrange multiplier $\lambda$ for the budget and multipliers $\theta_s \ge 0$ for the constraints $\gamma_s\ge 0$, the Karush--Kuhn--Tucker (KKT) conditions are therefore necessary~\footnote{Slater's condition holds since the uniform allocation $\gamma_s=1/K$ lies in the relative interior of the feasible region and yields a finite loss.} and sufficient for optimality. They read
\begin{equation}
    \label{eq:kkt}
    \begin{cases}
        \sum_s\gamma_s^\star=1,
        \\[2pt]
        \theta_s^\star\geq0,\quad\gamma_s^\star\geq0,\quad\gamma_s^\star\theta_s^\star=0,
        \\[2pt]
        (\partial\widetilde{\mathcal L}/\partial\gamma_s)|_{\boldsymbol\gamma^\star}+\lambda^\star-\theta_s^\star=0 .
    \end{cases}
\end{equation}
If we assign a \textit{score} to each setting $s$ that is proportional to its marginal reduction in loss, $\widetilde g_s := -2\partial\widetilde{\mathcal L}/\partial\gamma_s = \sum_l A_{ls}|\alpha_l|/\zeta_l^{3/2}$, then at optimality, $\widetilde g_s^\star=2(\lambda^\star-\theta_s^\star)$. Therefore, every \textit{active} setting ($\gamma_s^\star>0$) has score $2\lambda^\star$, and no \textit{inactive} setting can have a higher score. Since $\sum_s\gamma_s\widetilde g_s=\widetilde{\mathcal L}$, the common active score at optimality equals the optimal rescaled loss $\widetilde{\mathcal L}_\infty^\star$.

\begin{figure*}[t]
    \centering
    \includegraphics[width=1.0\textwidth]{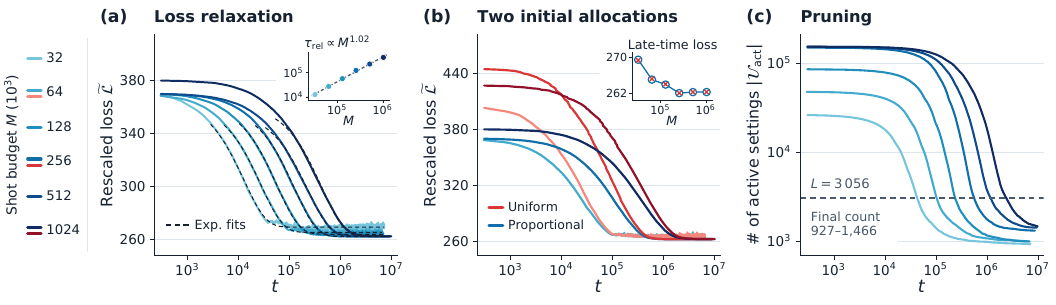}
    \caption{Optimization dynamics of \textit{SimplexFlow} for the 16-qubit $\mathrm{NH}_3$ Hamiltonian ($L=3056$ Pauli terms) with QWC grouping. Here, we pick $M\in [32,64,128,\cdots,1024]\times 10^3$, set mini-batch size to at least $300$, and allow at most $300$ shot transfers per epoch. (a)~Rescaled loss $\widetilde{\mathcal{L}} = \sqrt{M}\mathcal{L}(\mathbf{r})$ plotted against $t$, the number of shots transferred cumulatively throughout optimization. Dashed curves are fits to $c_0+c_1\exp(-t/\tau_{\rm rel})$, with relaxation time following $\tau_\mathrm{rel}\propto M^{1.02}$. The blue curves (marked ``Proportional'') represent initialization pattern set by ShadowGrouping~\cite{gresch_guaranteed_2025}, where we cap the number of distinct settings at $50L$. (b)~The red curves (marked ``Uniform'') represent the same heuristic generation, but with shots uniformly redistributed among settings. Inset highlights that different initializations with budget $M$ result in nearly identical late-time losses, and the late-time loss itself appears to converge at sufficiently large $M$. (c)~Number of active settings $|\mathcal{U}_\mathrm{act}|$ throughout optimization. At late times, $|\mathcal{U}_\mathrm{act}|$ falls consistently below $L$, the total number of Pauli terms, marked by the dashed line.}
    \label{fig:simplexflow-relaxation}
\end{figure*}

Generically, the solution $\boldsymbol{\gamma}^\star$ to the optimization problem Eq.~\eqref{eq:continuous-optimization-problem} is not unique. Nevertheless, the structure of the KKT conditions implies the following.
\begin{theorem}
\label{thm:hit-support}
Every minimizer $\boldsymbol\gamma^\star$ of Eq.~\eqref{eq:continuous-optimization-problem} gives the unique optimal hit fractions $\boldsymbol\zeta^\star=A\boldsymbol\gamma^\star$, and there exists a minimizer $\boldsymbol\gamma^\star$ with at most $L$ active settings.
\end{theorem}
Here, uniqueness of $\boldsymbol\zeta^\star$ follows from strict convexity. The second part of the statement guarantees that there exists an optimal allocation involving at most as many active settings (workers) as there are subtasks, regardless of how large the candidate pool $K = |\mathcal{U}|$ is (see Appendix~\ref{app:simplexflow}). The optimal loss is therefore $\widetilde{\mathcal{L}}_\infty^\star = \sum_l|\alpha_l|/\sqrt{\zeta_l^\star}$.

\textit{SimplexFlow.}---In practice, we are interested in the discrete problem of shot allocation in measurement settings subject to a budget constraint $M$, where we are restricted to integer lattice points as illustrated by Fig.~\ref{fig:concept}(c). Nevertheless, the continuous KKT balance offers a simple guideline for redistributing shots among those settings.

We start from any integer allocation satisfying Eq.~\eqref{eq:OR-setup}, obtained, for instance, from a reservoir of randomly generated settings or from a heuristic grouping method~\cite{gresch_guaranteed_2025,veltheim_optimizing_2025,huidobro_initializations_2026}. At each update we draw a random mini-batch $\mathcal B$ from the active settings $\mathcal U_{\rm act}=\{U^{(s)}:r_s>0\}$ and, as in the continuous case, compute their $g$-scores as
\begin{equation}
    \label{eq:integer-score}
    g_s=-2\frac{\partial\mathcal L}{\partial r_s}
    =\sum_l A_{ls}\frac{|\alpha_l|}{z_l^{3/2}}.
\end{equation}

We then allow the settings within $\mathcal B$ to trade integer shots with each other, keeping their total number of shots unchanged. For a transfer of $\Delta r$ shots from $s'$ to $s$, the first-order approximation $-\Delta\mathcal L\simeq\frac{\Delta r}{2}(g_s-g_{s'})$ predicts a decrease in the loss whenever $g_s>g_{s'}$. This motivates redistributing shots from settings with below-average $g$-scores to those with above-average $g$-scores within $\mathcal B$. Once a setting loses its last shot, it becomes inactive and is no longer selected for subsequent mini-batches. To preserve coverage of every Pauli term, we correct proposed transfers that would reduce any hit count $z_l$ to zero.

Algorithms~\ref{alg:simplexflow} and~\ref{alg:step-advice} in Appendix~\ref{app:simplexflow} provide the pseudocode for \textit{SimplexFlow} and its shot redistribution procedure. Each update follows the local gradient of $\mathcal L$, subject to integer rounding and coverage constraints. The number of active settings is nonincreasing throughout the optimization, even though the loss contains no explicit penalty on the number of active settings.

\begin{figure*}[t]
    \centering
    \includegraphics[width=0.9\textwidth]{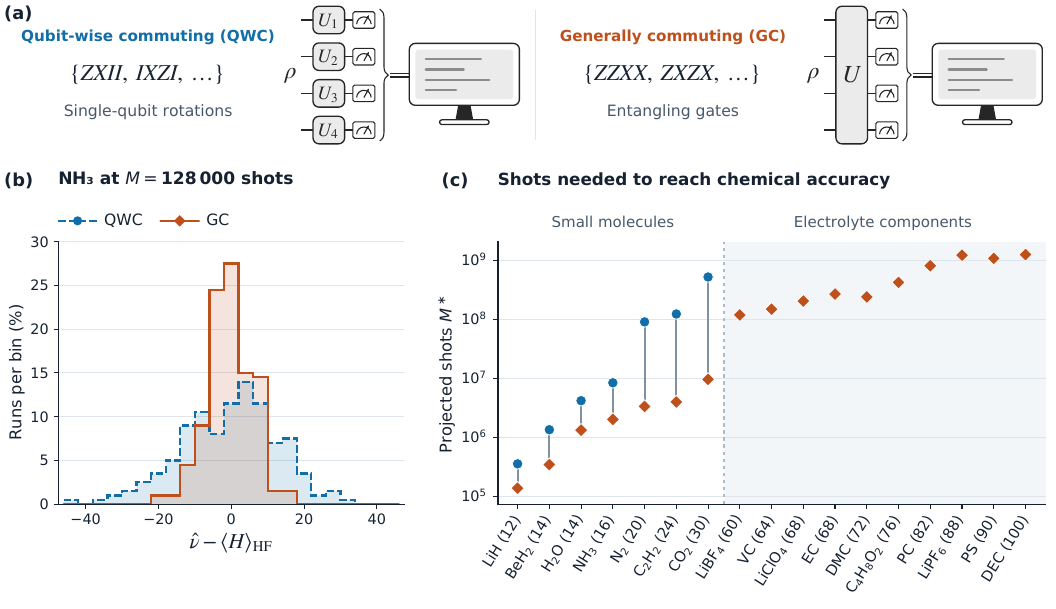}
    \caption{\label{fig:precision} Two grouping rules and energy estimation with \textit{SimplexFlow} on HF states. (a)~QWC groupings can be realized with settings built from single-qubit rotations, whereas GC groupings generically require entangling gates. (b)~Comparison of error distribution between QWC and GC groupings overlaid on a histogram of bin width $4$~mHa, each optimized by \textit{SimplexFlow} and simulated with $200$ independent repetitions. Both measure the same $|\Psi_\mathrm{HF}\rangle$ and $\mathrm{NH}_3$ Hamiltonian with $M=128,000$ shots. (c)~The projected shot count $M^\ast$ among the tested allocations for chemical accuracy, shown for each molecule and grouping. Here, reaching chemical accuracy is defined as having an RMS error of $1.6$~mHa. We use the exactly computed variance $\mathrm{Var}_\mathrm{HF}[\hat\nu]$ at the respective \textit{SimplexFlow} budget $M$ and scale the allocations proportionately. For the $7$ small molecules (12--30 qubits), both QWC and GC projections are shown, and QWC groupings require more shots than GC. For the $10$ electrolyte components (60--100 qubits), we only make the GC projection.}
\end{figure*}

Fig.~\ref{fig:simplexflow-relaxation} illustrates optimization dynamics of \textit{SimplexFlow} for the 16-qubit $\mathrm{NH}_3$ Hamiltonian in the STO-3G basis using the Jordan--Wigner encoding~\cite{mcardle_quantum_2020}. We restrict each measurement setting to qubit-wise commuting (QWC) Pauli terms [Fig.~\ref{fig:precision}(a)]. For each budget $M$, we generate a common set of measurement settings using ShadowGrouping~\cite{gresch_guaranteed_2025} and compare two initial allocations---shots are assigned either proportionally to the sampling frequencies of the settings or redistributed among them uniformly. For proportional initialization, the loss functions relax with a fitted timescale $\tau_{\mathrm{rel}}\propto M^{1.02}$, nearly linear in the budget $M$, where time $t$ is measured by the shots exchanged cumulatively by \textit{SimplexFlow} [Fig.~\ref{fig:simplexflow-relaxation}(a)]. At each tested budget, the two different allocations reach nearly identical late-time losses despite their different initial values [Fig.~\ref{fig:simplexflow-relaxation}(b)]. We also show that the number of active settings decays over time by approximately one to two orders of magnitude, falling consistently below the number of Pauli terms $L$ [Fig.~\ref{fig:simplexflow-relaxation}(c)]. This observation is consistent with Theorem~\ref{thm:hit-support}, which states that the continuous problem admits an optimal allocation with at most $L$ active settings.

\textit{Optimality certificate and error bounds.}---How well have we optimized $\mathcal{L}(\mathbf{r})$ to its minimum? The continuous problem offers the helpful intuition that at optimality, all active settings must have the same $g$-scores, and no inactive setting can have a higher score. We therefore define the following quantity to capture levelness of $g$-scores:
\begin{equation}
    \label{eq:gamma}
    \Gamma=\frac{\max_s g_s}{M^{-1}\sum_s r_sg_s}
    =\frac{M\max_s g_s}{\mathcal L(\mathbf r)}
    \geq 1,
\end{equation}
where we take the ratio between the maximum $g$-score and the weighted average of $g$-scores among all settings $\mathcal{U}$. We call this the \textit{optimality certificate}, since in the continuous limit, the KKT conditions are equivalent to $\Gamma = 1$. Let $\mathcal{L}^\star_\infty := \widetilde{\mathcal{L}}^\star_\infty/\sqrt{M}$ denote the rescaled continuous optimum. Then for the discrete problem, we have
\begin{theorem}
\label{thm:loss-certificate}
For any strategy $(\mathcal U,\mathbf r)$, the minimum loss $\mathcal L^\star:=\min_\mathbf{r}\mathcal{L}(\mathbf{r})$ over integer allocations on the same ensemble $\mathcal{U}$ at the same budget $M$ obeys
\begin{equation}
    \frac{\mathcal L(\mathbf r)}{\sqrt{\Gamma}}
    \leq \mathcal{L}^\star_\infty
    \leq \mathcal L^\star\leq \mathcal L(\mathbf r).
\end{equation}
\end{theorem}
This directly certifies that $\mathcal{L}(\mathbf{r})\le \sqrt{\Gamma}{\mathcal{L}}_\infty^\star$, thus no further reallocation can reduce the loss by a factor greater than $\sqrt{\Gamma}$. See Appendix~\ref{app:score-certificate} for the proof.

Consequently, using the state-agnostic error bound, $|\hat\nu-\langle H\rangle_\rho| \leq \sqrt{2\log(2/\delta)}\mathcal L \leq \sqrt{2\Gamma\log(2/\delta)}\mathcal L_\infty^\star$ with probability at least $(1-\delta)$. Thus when $\Gamma$ is close to unity, this Hoeffding bound is nearly optimal among all feasible shot allocations over $\mathcal U$ at the same budget.

Minimizing $\mathcal L$ tightens the state-agnostic upper bound $\sqrt{\mathrm{Var}_\rho[\hat\nu]}\leq\mathcal L$ on the RMS error. However, this bound can be quite loose for some states, and $\mathcal{L}^2$ generically overestimates the actual variance~\footnote{One should distinguish between $\mathrm{Var}_\rho[\hat\nu]$, the measurement estimator variance, and $\mathrm{Var}_\rho[H]:=\langle H^2\rangle_\rho - \langle H\rangle_\rho^2$, the physical variance. We focus on the former.} by a wide margin. Consequently, this bound alone does not imply that an $\mathcal{L}$-optimal strategy always yields smaller estimation errors than an $\mathcal{L}$-suboptimal one. This opens the possibility of obtaining sharper precision guarantees by incorporating prior information about the estimator variance.

Remarkably, the same optimality certificate $\Gamma$ also bounds the perturbation of each individual shot to the estimation error. Specifically, the single-shot contribution to the full estimator $\hat\nu^{(s,r)} = \sum_{l} A_{ls}{\alpha_l}\hat\mu^{(s,r)}(Q^{(l)})/{z_l}$ satisfies $|\hat\nu^{(s,r)}|\le \mathcal{L}\sqrt{\Gamma/M}$ (shown in Appendix~\ref{app:repeat}). Combining this with prior information about the estimator variance allows us to derive a sharper error bound using Bernstein's inequality~\cite{boucheron_concentration_2013}.

Suppose that, for a measurement strategy $(\mathcal U,\mathbf r)$ with budget $M$, we have a known upper bound $\sigma_0^2>0$ on the estimator variance, i.e., $\mathrm{Var}_\rho[\hat\nu]\leq\sigma_0^2$. Here we ask: how many repetitions of the same strategy are needed to guarantee a desired accuracy? We have
\begin{theorem}
\label{thm:replication-informal}
Consider any measurement strategy with budget $M$ whose estimator satisfies $\mathrm{Var}_\rho[\hat\nu]\le \sigma_0^2$. It suffices to repeat the strategy independently for
\begin{equation}
    R=\left\lceil\frac{2\sigma_0^2\log(2/\delta)}{\epsilon^2}
    \left(1+\epsilon/C\right)\right\rceil
\end{equation}
times to obtain an estimation of $\langle H\rangle_\rho$ such that, with probability at least $(1-\delta)$, its error is smaller than $\epsilon$. Here, the constant $C=\frac{3\sigma_0^2}{2\mathcal{L}}\sqrt{M/\Gamma}$ has units of energy.
\end{theorem}
By $R$ repetitions, we are equivalently implementing $(\mathcal{U}, R\mathbf{r})$ with a total budget of $RM$ without further optimization. Note that the same optimality certificate $\Gamma$ that controls how optimal $\mathcal{L}$ is also controls a correction of order $\epsilon^{-1}$ to the shots needed at certain accuracy. This can improve upon the state-agnostic bound in~\cite{gresch_guaranteed_2025} by using some knowledge of the second moment of the estimator $\hat\nu$. The proof (see Appendix~\ref{app:repeat}) uses Bernstein's inequality~\cite{boucheron_concentration_2013} to tame the tail of $\hat\nu$ arising from individual shots.

\textit{Quantum chemistry benchmark.}---We compare the number of shots required to estimate molecular energies with \textit{SimplexFlow} under two grouping rules [Fig.~\ref{fig:precision}(a)]. Under qubit-wise commuting (QWC) grouping, the terms in each group commute on every qubit, so single-qubit rotations suffice to measure them together~\cite{kandala_hardware_2017,verteletskyi_measurement_2020,crawford_efficient_2021,gresch_guaranteed_2025}. Generally commuting (GC) grouping requires only that the Pauli strings commute pairwise~\cite{jena_partitioning_2019}. A Clifford circuit can simultaneously diagonalize any such set of Pauli strings, while it generically requires entangling gates~\cite{yen_measuring_2020,yen_cartan_2021,miller_hardware-tailored_2024,lu_joint_2026}.

We first benchmark \textit{SimplexFlow} against ShadowGrouping~\cite{gresch_guaranteed_2025}, overlapped grouping measurement (OGM)~\cite{wu_overlapped_2023}, and adaptive estimation of quantum observables \mbox{(AEQuO)}~\cite{shlosberg_adaptive_2023} in Table~\ref{tab:shots-methods-comparison}. We use QWC grouping for \textit{SimplexFlow} so that all four methods optimize over product Pauli measurements. For each of the four molecular Hamiltonians (12--16 qubits), we project the number of shots needed to estimate the energy of its exact ground state $|\Psi_\mathrm{GS}\rangle$ with a mean absolute error (MAE) of $1.6$~mHa. We fit the error curves for \textit{SimplexFlow} using our own simulations. The projections for the other three methods use the fit parameters released with the ShadowGrouping benchmark~\cite{gresch_guaranteed_2025} (Appendix~\ref{app:benchmarks}). Among the four methods compared, \textit{SimplexFlow} achieves the lowest projected shots for three of the four molecules, with a nearly threefold reduction for $\mathrm{H}_2\mathrm{O}$ relative to the best competing method. Only for $\mathrm{BeH}_2$ does ShadowGrouping~\cite{gresch_guaranteed_2025} hold a modest advantage, with \textit{SimplexFlow} requiring only $\sim11\%$ more shots. Remarkably, these gains are achieved by optimizing a state-agnostic loss function, without any knowledge of the target ground state.

\begin{table}[t]
    \caption{\label{tab:shots-methods-comparison} Simulated projected shots $M^\ast_\mathrm{MAE}$ (in units of $10^5$) to reach chemical accuracy ($1.6$~mHa) on exact molecular ground states. All methods use product measurements and the same molecular Hamiltonians (STO-3G, JW encoding).}
    \centering
    \setlength{\tabcolsep}{3.5pt}
    \begin{ruledtabular}
        \begin{tabular}{lcccc}
            Method & LiH & BeH$_2$ & H$_2$O  & NH$_3$ \\
            ~ & $n=12$ & $n=14$ & $n=14$ & $n=16$\\
            \hline
            ShadowGrouping~\cite{gresch_guaranteed_2025} & 3.73 & \textbf{7.46} & 95.9 & 68.8 \\
            OGM~\cite{wu_overlapped_2023} & 7.02 & 33.7 & 294 & 1090 \\
            AEQuO~\cite{shlosberg_adaptive_2023} & 6.93 & 15.1 & 93.3 & 679 \\
            \hline
            \textit{SimplexFlow} (QWC) & \textbf{2.57} & 8.28 & \textbf{31.3} & \textbf{57.8} \\
        \end{tabular}
    \end{ruledtabular}
\end{table}

To assess scalability, we evaluate \textit{SimplexFlow} on Hartree--Fock (HF) states $|\Psi_\mathrm{HF}\rangle$ for $17$ molecular Hamiltonians. We test both QWC and GC grouping rules on seven small molecules and GC alone on ten lithium-ion battery electrolyte components~\cite{xu_nonaqueous_2004,rice_quantum_2021,hossain_quantum_2026}. For the HF state of $\mathrm{NH}_3$, GC yields a substantially narrower distribution of energy errors than QWC at the same budget of $128\times 10^3$ shots per estimate [Fig.~\ref{fig:precision}(b)]. Intuitively, GC grouping enlarges the set of Pauli terms accessible within a single measurement setting, allowing more terms to be measured at once~\cite{gokhale_measurement_2020}. This additional flexibility can improve sampling efficiency, although the resulting variance also depends on the shot allocation and correlations between jointly measured terms~\cite{hamamura_efficient_2020,zahariev_certified_2026}.

At a target root-mean-square (RMS) energy error of $1.6$~mHa, GC reduces the projected shot count relative to QWC by factors ranging from $2.6$ to $54$ across the seven small molecules [Fig.~\ref{fig:precision}(c) and Table~\ref{tab:measurement-resources}]. The largest reduction occurs for $\mathrm{CO}_2$, where the projected cost falls from $5.29\times10^8$ shots with QWC to $9.77\times10^6$ with GC. For diethyl carbonate (DEC), the largest system studied ($100$ qubits and $8.7$ million Pauli terms), we project $1.27\times10^9$ shots with GC at the same precision.

\textit{Discussion and outlook.}---Our work has identified a systematic framework that draws a connection between designing efficient large-scale quantum measurement strategies and a well-defined convex optimization problem. We prove that, regardless of the size of the candidate ensemble, the continuous optimization problem admits an optimal allocation supported on at most $L$ measurement settings, where $L$ is the number of Pauli terms in the observable. We have introduced an efficient and scalable algorithm, \textit{SimplexFlow}, to search for near-optimal shot allocations under a fixed measurement budget $M$. We have demonstrated effectiveness by comparisons with recent state-of-the-art methods, and pushed the boundary of error estimation to quantum chemistry Hamiltonians of up to $100$ qubits and $8.7$ million Pauli terms.

While we have focused on $\mathcal{L}(\mathbf{r})$, other convex loss functions, such as those derived from concentration inequalities~\cite{li_resource-optimized_2025} or more general inverse-power losses~\cite{lu_joint_2026}, merit further investigation. More broadly, our resource allocation framework may extend to other scheduling problems in quantum computation. One example is Hamiltonian simulation, where different Hamiltonian terms can be assigned different Trotter step sizes~\cite{wecker_gate-count_2014,poulin_trotter_2015}. It would be interesting to explore whether similar optimization principles can be used to minimize simulation errors under a fixed gate budget.

\textit{Note added.}---During preparation of this manuscript, we became aware of two concurrent and independent works. Murta \emph{et al.}~\cite{murta_fast_2026} optimize continuous shot allocations for Pauli basis measurements and certify their near-optimality. Lu \emph{et al.}~\cite{lu_joint_2026} investigate a structured class of shallow Clifford measurements and derive analytical results for the continuous optimization problem.

\textit{Acknowledgments.}---This work is supported by Quantum Science and Technology-National Science and Technology Major Project (2023ZD0300200), the National Natural Science Foundation of China Grant (No.~12621004, No.~12361161602), NSAF (Grant No.~U2330201), Beijing Natural Science Foundation Z250004, Beijing Science and Technology Planning Project (Grant No.~Z25110100810000), National Natural Science Foundation of China 12405014, and the High-performance Computing Platform of Peking University. The numerical simulations were performed using MindSpore Quantum~\cite{xu2024mindsporequantumuserfriendlyhighperformance}, a user-friendly high-performance package. Code and data available at~\url{https://github.com/tianyilipku/Simplex-Flow}

\textit{AI disclosure.}---OpenAI o3, GPT-5, and DeepSeek V4 were used to assist with programming, and GPT-6.2 Astra was used to proofread the manuscript. The authors take full responsibility for its content.

\bibliography{ref}

\clearpage
\onecolumngrid
\appendix
\setcounter{secnumdepth}{1}
\counterwithin{theorem}{section}
\renewcommand{\thetheorem}{\Alph{section}.\arabic{theorem}}
\providecommand{\theHtheorem}{}
\renewcommand{\theHtheorem}{appendix.\Alph{section}.\arabic{theorem}}
\makeatletter
\let\c@lemma\c@theorem
\let\c@proposition\c@theorem
\let\c@corollary\c@theorem
\let\thelemma\thetheorem
\let\theproposition\thetheorem
\let\thecorollary\thetheorem
\let\theHlemma\theHtheorem
\let\theHproposition\theHtheorem
\let\theHcorollary\theHtheorem
\makeatother

\begin{center}
    {\large\bfseries Supplemental Material for: \\[1pt] SimplexFlow: Efficient Quantum Measurements at Scale \par}

    \vspace{0.8em}

    {\normalsize Qi Camm Huang,$^{1,\,2,\,\ast}$ Tianyi Li,$^{3,\,\ast}$ Bujiao Wu,$^{4}$ and Xiao Yuan$^{3}$ \par}

    \vspace{0.4em}

    {\small{\itshape $^{1}$Department of Physics, National University of Singapore, Singapore 117551\\
    $^{2}$Centre for Quantum Technologies, National University of Singapore, Singapore 117543\\
    $^{3}$Center on Frontiers of Computing Studies, School of Computer Science, Peking University, Beijing 100871, China\\
    $^{4}$International Quantum Academy, Shenzhen 518048, China\\}
    (Dated: \today) \par}

\end{center}
\vspace{0.8em}

In this supplemental material, we provide additional details to the discussion in the main text, proofs for the Theorems, and additional numerical results supporting the main text. The Appendices are organized as follows: in Appendix~\ref{app:stat-shadow}, we review the statistical properties of the estimator $\hat\nu$, and show the state-agnostic bound $\mathrm{Var}_\rho[\hat\nu]\le\mathcal{L}^2$ in the main text. In Appendix~\ref{app:bounds-and-norms}, we prove Theorems~\ref{thm:loss-certificate} and~\ref{thm:replication-informal} and show that, for any $0<\delta<1$, the state-independent Hoeffding bound $|\hat\nu-\langle H\rangle_\rho| \leq\sqrt{2\log(2/\delta)}\,\mathcal L$ holds with probability at least $(1-\delta)$. In Appendix~\ref{app:simplexflow}, we prove Theorem~\ref{thm:hit-support} for the continuous optimization problem and present the pseudocode for \textit{SimplexFlow} to the discrete counterpart. Finally, in Appendix~\ref{app:benchmarks}, we discuss more details of our numerical results.

\section{Basic statistical properties of classical-shadow-based strategies}
\label{app:stat-shadow}

In this Section, we provide details on the statistics of the estimators introduced in the main text. In particular, we demonstrate that the estimators used in the main text are indeed unbiased, and analyze a few variance proxies.

By definition, a \textit{measurement setting} $U$ acts on the unknown state $\rho\mapsto U\rho U^\dagger$ and, upon measuring in the computational basis $\{|b\rangle\}$, produces a classical snapshot $\hat\sigma_{U,b}:= U^\dagger|b\rangle\langle b|U$ with probability $p(b|U)=\langle b|U\rho U^\dagger |b\rangle$. This motivates the single-shot estimator in setting $U$ for a Hermitian observable $Q$, defined as
\begin{equation}
    \hat\mu(Q):=\mathrm{Tr}(\hat\sigma_{U,b}Q)=\langle b|UQU^\dagger|b\rangle,
\end{equation}
which forms an unbiased estimate of $\mathrm{Tr}(\rho Q) = \langle Q\rangle_\rho$ for arbitrary $\rho$ if and only if $Q$ is diagonalized by $U$, i.e., $UQU^\dagger$ is diagonal in the computational basis. This is because
\begin{equation}
    \begin{aligned}
        \underset{b}{\mathbb{E}}\left[\hat\mu(Q)\right] &= \sum_b p(b|U) \langle b|UQU^\dagger|b\rangle = \sum_b \langle b|U\rho U^\dagger|b\rangle\langle b|UQU^\dagger|b\rangle
        \\
        &= \sum_b \langle \tilde b|\rho|\tilde b\rangle\langle\tilde b|Q|\tilde b\rangle = \mathrm{Tr}(\rho \tilde Q_\mathrm{diag}),
    \end{aligned}
\end{equation}
where $|\tilde b\rangle\equiv U^\dagger |b\rangle$ forms a rotated basis, and $\tilde Q_\mathrm{diag}\equiv\sum_b \langle\tilde b|Q|\tilde b\rangle|\tilde b\rangle\langle\tilde b|$ is the diagonal part of $Q$ in the $\{|\tilde b\rangle\}$ basis.

In our Setup, an ensemble of such rotation settings $\mathcal{U} = \{U^{(s)}\}_{s=1}^K$ shares a total budget of $M = \sum_{s=1}^K r_s$ shots. The target observable $H=\sum_{l=1}^L\alpha_l Q^{(l)}$ can be thought of as a collection of $L$ subtasks, each of which a Pauli term $Q^{(l)}$ to estimate. Each setting $U^{(s)}$, effectively a \textit{worker}, can simultaneously \textit{hit} the Pauli terms that it diagonalizes, i.e., Pauli terms with indices $A_s \equiv \{l|A_{ls} = \delta_{Q^{(l)}\triangleright U^{(s)}}=1\}$. Hence, using the single-shot estimators $\hat\mu^{(s,r)}(Q^{(l)})$, the subtask estimator $\hat\nu_l$ and full estimator $\hat\nu = \sum_l\hat\nu_l$ given by Eq.~\eqref{eq:estimator-def} are unbiased:
\begin{equation}
    \mathbb{E}[\hat\nu_l] = \frac{\alpha_l}{z_l}\sum_{(s,r)} \mathbb{E}\left[ \hat\mu^{(s,r)}(Q^{(l)}) \right] = \frac{\alpha_l}{z_l}\underbrace{\sum_s r_sA_{ls}}_{z_l}\langle Q^{(l)}\rangle_\rho=\alpha_l\underbrace{\langle Q^{(l)}\rangle_\rho}_{E_l},\quad\text{and}\quad \mathbb{E}[\hat\nu] = \sum_l\mathbb{E}[\hat\nu_l] = \sum_l\alpha_l E_l = \langle H\rangle_\rho,
\end{equation}
where $\sum_{(s,r)}$ is a shorthand for $\sum_{s=1}^K\sum_{r=1}^{r_s}$, the summation over all shots. From a different perspective, the full estimator $\hat\nu$ can be decomposed into contributions coming from the $M$ independent shots:
\begin{equation}
    \hat\nu = \sum_l\hat\nu_l= \sum_{(s,r)}   \underbrace{\sum_{l\in A_s} \frac{\alpha_l}{z_l} \hat\mu^{(s,r)}(Q^{(l)})}_{\hat\nu^{(s,r)}} = \sum_{(s,r)}\hat\nu^{(s,r)},
\end{equation}
where $\hat\nu^{(s,r)}$ tracks each individual shot, which forms an unbiased estimation for the batched observable
\begin{equation}
    B^{(s)}:= \sum_{l\in A_s} \frac{\alpha_l}{z_l} Q^{(l)},\quad\text{with}\quad H = \sum_{s}r_s B^{(s)}\quad\text{and}\quad\mathbb{E}\left[\hat\nu^{(s,r)}\right] = \langle B^{(s)}\rangle_\rho.
\end{equation}
Crucially, each $\hat\nu^{(s,r)}$ can only take values from $\mathrm{spec}(B^{(s)})$, the spectrum of $B^{(s)}$, which lie within a window of width $\mathrm{diam}(\mathrm{spec}(B^{(s)}))$. For nontrivial Paulis $Q^{(l)}$, the spectrum is guaranteed to lie within
\begin{equation}
    \label{eq:spec-width-bound}
    \mathrm{spec}(B^{(s)}) \subseteq \left[ -\sum_{l\in A_s}\frac{|\alpha_l|}{z_l}, \sum_{l\in A_s}\frac{|\alpha_l|}{z_l} \right].
\end{equation}

Although the estimators remain unbiased regardless of $\rho$, their variances are generally state-dependent, making it important to understand how they behave. In particular, the full variance $\mathrm{Var}_\rho[\hat\nu] = \sum_{(s,r)} \mathrm{Var}_\rho[\hat\nu^{(s,r)}]$, where
\begin{equation}
    \begin{aligned}
        \mathrm{Var}_\rho\left[\hat\nu^{(s,r)}\right] &= \mathbb{E}\left[
        \sum_{l,l'\in A_s} \frac{\alpha_l \alpha_{l'}}{z_l z_{l'}} \left(\hat\mu^{(s,r)}(Q^{(l)}) - E_l\right)\left(\hat\mu^{(s,r)}(Q^{(l')}) - E_{l'} \right)
        \right]
        \\
        &= \sum_{l,l'\in A_s} \frac{\alpha_l}{z_l}\frac{\alpha_{l'}}{z_{l'}} \mathrm{Cov}\left( \hat\mu^{(s,r)}(Q^{(l)}), \hat\mu^{(s,r)}(Q^{(l')})\right)
        \\
        &\le \sum_{l,l'\in A_s} \frac{|\alpha_l|}{z_l}\frac{|\alpha_{l'}|}{z_{l'}}\sqrt{\mathrm{Var}_\rho\left[\hat\mu^{(s,r)}(Q^{(l)})\right] \mathrm{Var}_\rho\left[\hat\mu^{(s,r)}(Q^{(l')})\right]}
        \\
        &= \left( \sum_{l\in A_s} \frac{|\alpha_l|}{z_l}\sqrt{1-E_l^2} \right)^2\le \left(\sum_{l\in A_s}\frac{|\alpha_l|}{z_l}\right)^2.
    \end{aligned}
\end{equation}
Here, we use the Cauchy--Schwarz inequality $|\mathrm{Cov}(X, Y)|\le \sqrt{\mathrm{Var}[X]\mathrm{Var}[Y]}$ in the third line, and the fact that $\hat\mu^{(s,r)}(Q^{(l)})$ follows a two-point distribution on $\{\pm 1\}$ with expectation $E_l$ and variance $(1 - E_l^2)$ in the last line. Therefore, the variance of the full estimator follows
\begin{equation}
    \label{eq:var-bound}
    \begin{aligned}
        \mathrm{Var}_\rho[\hat\nu] &\le \sum_{s} r_s\left(\sum_{l\in A_s}\frac{|\alpha_l|}{z_l}\sqrt{1-E_l^2}\right)^2 = \sum_{l,l'}\underbrace{\left(\sum_s r_s A_{ls}A_{l's}\right)}_{z_{ll'}}\frac{|\alpha_l|}{z_l}\frac{|\alpha_{l'}|}{z_{l'}}\sqrt{1-E_l^2}\sqrt{1-E_{l'}^2}
        \\
        &= \sum_{l,l'} \frac{z_{ll'}}{z_l z_{l'}}|\alpha_l|\,|\alpha_{l'}|\sqrt{1-E_l^2}\sqrt{1-E_{l'}^2} \le \sum_{l,l'}\sqrt{z_l z_{l'}}\frac{|\alpha_l|}{z_l}\frac{|\alpha_{l'}|}{z_{l'}}\sqrt{1-E_l^2}\sqrt{1-E_{l'}^2}
        \\
        &= \left(\sum_{l}\frac{|\alpha_l|}{\sqrt{z_l}}\sqrt{1-E_l^2}\right)^2 = \|\mathbf{h}^\natural\|_1^2 \le \left(\sum_{l}\frac{|\alpha_l|}{\sqrt{z_l}}\right)^2 = \|\mathbf{h}\|_1^2,
    \end{aligned}
\end{equation}
where $z_{ll'}\equiv \sum_s r_s A_{ls} A_{l's}$ denotes the simultaneous hit count of $Q^{(l)}$ and $Q^{(l')}$, and we have used $z_{ll'} \le\min(\sum_s r_s A_{ls}, \sum_s r_s A_{l's}) = \min(z_l, z_{l'})\le \sqrt{z_lz_{l'}}$ in the second line. In the third line, we make use of the $L$-dimensional vectors $\mathbf{h}^\natural$ and $\mathbf{h}$ defined component-wise as
\begin{equation}
    h_l^\natural = \frac{|\alpha_l|}{\sqrt{z_l}}\sqrt{1-E_l^2},\quad\text{and}\quad h_l = \frac{|\alpha_l|}{\sqrt{z_l}},
\end{equation}
each capturing ``how well'' the $l$-th subtask has been covered. At this point, one could already use the bound on variance above and Chebyshev inequality to provide an error estimation of $|\hat\nu - \langle H\rangle_\rho|\le \|\mathbf{h}\|_1 / \sqrt{\delta}$ with probability at least $(1-\delta)$. However, as we will see in the next Section, this does not make use of the knowledge that $\hat\nu$ comprises the sum of a large amount ($M$) of independent random variables $\hat\nu^{(s,r)}$, each of which lies within a bounded interval. This motivates a tighter error tail bound, which we will discuss in detail in Appendix~\ref{app:bounds-and-norms}.

While $\|\mathbf{h}^\natural\|_1^2$ and $\|\mathbf{h}\|_1^2$ both provide upper bounds on variance, they are generically not tight. It is sometimes helpful to define the \textit{diagonal variance} by discarding the correlations between distinct Pauli terms, namely
\begin{equation}
    \begin{aligned}
        \mathrm{DiagVar}_\rho\left[\hat\nu\right] &:= \sum_l\mathrm{Var}_\rho[\hat\nu_l] = \sum_l \frac{\alpha_l^2}{z_l}(1-E_l^2) = \|\mathbf{h}^\natural\|_2^2
        \\
        &\le \sum_l\frac{\alpha_l^2}{z_l} = \|\mathbf{h}\|_2^2,
    \end{aligned}
\end{equation}
and use it as an approximation of the variance. Here, we have used
\begin{equation}
    \mathrm{Var}_\rho[\hat\nu_l] = \frac{\alpha_l^2}{z_l^2}\sum_{(s,r)} A_{ls}  (1-E_l^2) = \frac{\alpha_l^2}{z_l^2}\sum_s r_s A_{ls}(1-E_l^2) = \frac{\alpha_l^2}{z_l}(1-E_l^2) =(h_l^{\natural})^2,
\end{equation}
in the first line. The approximation of $\mathrm{Var}_\rho[\hat\nu]$ by $\mathrm{DiagVar}_\rho[\hat\nu]$ is justified when the net covariance contribution is small compared with the diagonal part.

\section{Probabilistic bounds and loss functions}
\label{app:bounds-and-norms}
In this Section, we provide details of error tail bounds given some information of the shadow strategy, and incentivize the rationale of introducing various loss functions. Results here are based on Appendix~\ref{app:stat-shadow}.

First, we introduce a Lemma (without proof) that controls the tail distribution of a sum of independent random variables, without assuming any knowledge of those individual random variables except for the windows that they almost surely lie in. We will later apply this to shadow strategies in a state-agnostic fashion.
\begin{lemma}[Two-sided Hoeffding inequality~\cite{hoeffding_probability_1963}]
\label{lemma:hoeffding}
Let $\{X_i\}_{i=1}^M$ be a collection of $M$ independent real-valued random variables satisfying
\begin{equation*}
    \mathbb{E}[X_i]=0\quad\text{and}\quad X_i\in[a_i, b_i]\quad\text{almost surely},
\end{equation*}
for all $i$. Let $S_M = \sum_{i=1}^M X_i$. Then for every $\epsilon > 0$,
\begin{equation}
    \label{eq:hoeffding-tail}
    \mathbb{P}\left[ |S_M| > \epsilon \right] \le 2\exp\left(\frac{-2\epsilon^2}{\sum_i(b_i-a_i)^2}\right).
\end{equation}
\end{lemma}
This is a tail bound that generalizes the Chebyshev argument in Appendix~\ref{app:stat-shadow}. As we will see, if we can lock down the window of each individual shot, we can provide a meaningfully tighter bound than Chebyshev. Notably, the tail bound in Eq.~\eqref{eq:hoeffding-tail} follows the form of a sub-Gaussian variable. Concretely, we say that a centered random variable $X$ (i.e., $\mathbb{E}[X] = 0$) is $\sigma^2$-sub-Gaussian if $\mathbb{P}[|X| > \epsilon] \le 2\exp\left(-\frac{\epsilon^2}{2\sigma^2}\right)$ for all $\epsilon > 0$.

Next, let us apply this Lemma to establish a state-agnostic tail bound for estimation error.
\begin{proposition}[Fully agnostic strategy tail bound]
\label{lemma:agnostic-inconfidence-bound}
For a shadow strategy $(\mathcal{U},\mathbf{r})$ such that every term is hit at least once ($z_l \ge 1$), denote $a_s := \sum_{l\in A_s}|\alpha_l|/z_l$, then for any $\epsilon > 0$
\begin{equation}
    \mathbb{P}\left[ \left| \hat\nu - \langle H\rangle_\rho \right| > \epsilon \right] \le 2\exp\left(-\frac{\epsilon^2}{2 V_a}\right),\quad\text{where}\quad V_a := \sum_s r_s a_s^2 = \sum_s r_s \left(\sum_{l\in A_s}\frac{|\alpha_l|}{z_l}\right)^2.
\end{equation}
\end{proposition}
\textit{Proof of Proposition~\ref{lemma:agnostic-inconfidence-bound}.} For each measurement shot $(s,r)$, construct a zero-mean random variable
\begin{equation}
    \hat X^{(s,r)} = \sum_{l\in A_s}\frac{\alpha_l}{z_l}\left[
    \hat\mu^{(s,r)}(Q^{(l)}) - E_l
    \right],
\end{equation}
and the sum of these $M$ independent random variables is exactly the estimation error
\begin{equation}
    S_M =\sum_{(s,r)} \hat X^{(s,r)} = \hat\nu - \sum_{l}\alpha_l E_l,
\end{equation}
which is zero-mean. According to Eq.~\eqref{eq:spec-width-bound}, each $\hat X^{(s,r)}$ lies within a window of width at most $2a_s = 2\sum_{l\in A_s}|\alpha_l|/z_l$. We thus obtain a tail distribution controlled by Lemma~\ref{lemma:hoeffding} through
\begin{equation}
    \mathbb{P}\left[ \left| \hat\nu - \langle H\rangle_\rho \right| > \epsilon \right] \le 2\exp\left(-\frac{2\epsilon^2}{\sum_{(s,r)}(2a_s)^2}\right) = 2\exp\left(-\frac{\epsilon^2}{2\sum_{s} r_s a_s^2}\right) = 2\exp\left(-\frac{\epsilon^2}{2V_a}\right).
\end{equation}
This shows the desired bound. $\quad\square$ \\ \textbf{Nota bene}. Additionally, $V_a$ satisfies the following via relaxing over the $z_{ll'}$ terms
\begin{equation}
    \begin{aligned}
        \label{eq:Va-relaxation}
        V_a &= \sum_s r_s a_s^2 = \sum_s r_s \left(\sum_{l\in A_s}\frac{|\alpha_l|}{z_l}\right)^2 = \sum_{s}r_s\sum_{l,l'}A_{ls}A_{l's}\frac{|\alpha_l|}{z_l}\frac{|\alpha_{l'}|}{z_{l'}}
        \\
        &= \sum_{l,l'}\frac{z_{ll'}}{z_l z_{l'}}|\alpha_l|\,|\alpha_{l'}| \le \sum_{l,l'}\frac{|\alpha_l|}{\sqrt{z_l}}\frac{|\alpha_{l'}|}{\sqrt{z_{l'}}} = \|\mathbf{h}\|_1^2,
    \end{aligned}
\end{equation}
where we used $z_{ll'}\equiv\sum_sr_s A_{ls}A_{l's}\le \min(z_l, z_{l'})\le \sqrt{z_l z_{l'}}$. It is thus immediately true that
\begin{equation}
    \mathbb{P}\left[ \left| \hat\nu - \langle H\rangle_\rho \right| > \epsilon \right] \le 2\exp\left(-\frac{\epsilon^2}{2 V_a}\right) \le 2\exp\left(-\frac{\epsilon^2}{2\|\mathbf{h}\|_1^2}\right).
\end{equation}
The state-agnostic tail bound gives the following error estimate at a prescribed confidence level.

\begin{corollary}[Agnostic error estimate]
\label{cor:agnostic-error-estimate}
For a shadow strategy $(\mathcal{U},\mathbf{r})$ as in Proposition~\ref{lemma:agnostic-inconfidence-bound} and any $0 < \delta < 1$, with probability at least $1-\delta$,
\begin{equation}
    |\hat\nu - \langle H\rangle_\rho| \le \sqrt{2V_a\log(2/\delta)}.
\end{equation}
\end{corollary}
\textit{Proof of Corollary~\ref{cor:agnostic-error-estimate}.} Set $\delta = 2\exp\left(-\frac{\epsilon^2}{2V_a}\right)$, then we obtain
\begin{equation}
    \mathbb{P}\left[ \left| \hat\nu - \langle H\rangle_\rho \right| > \sqrt{2V_a\log(2/\delta)} \right] \le \delta,
\end{equation}
which shows the desired statement. $\quad\square$ \\ \textbf{Nota bene}. Similarly, this corollary can be extended to $|\hat\nu - \langle H\rangle_\rho| \le \sqrt{2\log(2/\delta)}\|\mathbf{h}\|_1$ through Eq.~\eqref{eq:Va-relaxation}. This extended version is in analogy to the main theorem in~\cite{gresch_guaranteed_2025}. We see here that $\|\mathbf{h}\|_1=\mathcal{L}(\mathbf{r}) = \sum_l |\alpha_l|/\sqrt{z_l}$, our main loss function for \textit{SimplexFlow}, comes from a relaxation of $V_a$. If we did not employ such relaxation, optimizing over $V_a$ is an equally justified goal, which we leave for future work.

Up to this point, Corollary~\ref{cor:agnostic-error-estimate} and its relaxation provide state-agnostic bounds. Can we tighten them if we have some information about the estimator's variance, $\mathrm{Var}_\rho[\hat\nu]$? To this end, we quote the following lemma without proving.
\begin{lemma}[Two-sided Bernstein inequality~\cite{boucheron_concentration_2013}]
\label{lemma:bernstein}
Let $\{X_i\}_{i=1}^M$ be a collection of $M$ independent real-valued random variables satisfying
\begin{equation*}
    \mathbb{E}[X_i] = 0\quad\text{and}\quad |X_i|\le b\quad\text{almost surely},
\end{equation*}
for all $i$. Let $S_M = \sum_{i=1}^M X_i$ and $\sigma^2 = \mathrm{Var}[S_M] =\sum_{i=1}^M\mathrm{Var}[X_i]$. Then for every $\epsilon > 0$,
\begin{equation}
    \label{eq:bernstein}
    \mathbb{P}\left[ |S_M| > \epsilon \right] \le 2\exp\left( \frac{- \epsilon^2}{2 (\sigma^2 + b{\epsilon}/{3})} \right).
\end{equation}
\end{lemma}
This inequality assumes knowledge of the variance $\sigma^2$ of the sum of independent random variables, and offers a concrete competition between $\sigma$ and $b$, a uniform bound controlling how strongly an individual shot can perturb the sum. Indeed, if $|X_i|\le b\ll \sigma$, each individual shot $X_i$ can only contribute a minuscule perturbation to the sum whose typical value ranges in orders of $\sigma$. For our measurement strategies, the range of a single shot is controlled by Eq.~\eqref{eq:spec-width-bound}. We thus have:

\begin{proposition}[Variance-informed strategy tail bound]
\label{lemma:informed-inconfidence-bound}
For a shadow strategy $(\mathcal{U},\mathbf{r})$ such that every term is hit at least once ($z_l \ge 1$), suppose $\mathrm{Var}[\hat\nu]\le \sigma_0^2$ is known, and $b := 2\max_s a_s = 2\max_s\sum_{l\in A_s}|\alpha_l|/z_l$, then for any $\epsilon > 0$
\begin{equation}
    \mathbb{P}\left[ \left| \hat\nu - \langle H\rangle_\rho \right| > \epsilon\right] \le 2\exp\left(\frac{-\epsilon^2}{2(\sigma_0^2 + b\epsilon/3)}\right).
\end{equation}
\end{proposition}
\textit{Proof of Proposition~\ref{lemma:informed-inconfidence-bound}.} Apply Lemma~\ref{lemma:bernstein} and use $\sigma\le \sigma_0$. $\quad\square$

Concretely, for $\sigma>0$ one could relax to a slightly larger $\tilde\sigma^2 = (1+\eta)\sigma^2$ for $\eta > 0$ if we are interested only in the error window $\frac{\epsilon}{\sigma} \le 3\eta\frac{\sigma}{b}$. Lemma~\ref{lemma:bernstein} asserts that
\begin{equation}
    \mathbb{P}\left[ |S_M| > \epsilon \right] \le 2\exp\left( \frac{- \epsilon^2}{2 (\sigma^2 + b{\epsilon}/{3})} \right)\le 2\exp\left(\frac{-\epsilon^2}{2\tilde\sigma^2}\right),\quad\text{when}\quad \frac{\epsilon}{\sigma} \le 3\eta\frac{\sigma}{b},
\end{equation}
Thus the deviation of $S_M$ obeys a $\tilde\sigma^2$-sub-Gaussian tail bound within the stipulated window. For repetitions of a fixed measurement strategy with nonzero variance, $\sigma$ scales as $1/\sqrt M$ while $b$ scales as $1/M$. For an error $\epsilon$ set to a fixed multiple of $\sigma$, we may therefore take $\eta$ of order $1/\sqrt M$ and thus $\tilde{\sigma}^2 = (1 + \mathcal{O}(1/\sqrt{M}))\sigma^2$.

\subsection{Theorem~\ref{thm:loss-certificate}: What can we learn from the $g$-scores and $\Gamma$?}
\label{app:score-certificate}

The certificate $\Gamma$ compares the largest score over the full ensemble with the shot-weighted mean. For a feasible allocation, $\Gamma=1$ if and only if all active settings attain the maximum score. Inactive settings may have lower scores. By the KKT conditions, this is equivalent to $\mathbf r/M$ solving the continuous relaxation. We now prove an extension of Theorem~\ref{thm:loss-certificate}, including a bound on individual shot contributions.

\begin{theorem}[Optimality certificate and single-shot bound]
\label{thm:optimality}
For an integer strategy $(\mathcal U, \mathbf{r})$, write $\mathcal L=\|\mathbf h\|_1$ and $\mathcal L_s=\sum_{l\in A_s}|\alpha_l|/\sqrt{z_l}$. Compute $g_s=\sum_{l\in A_s}|\alpha_l|/z_l^{3/2}$ for every $s$ in the original ensemble, including those with $r_s=0$. At the same budget and on the same ensemble, the continuous and integer minimum losses, $\mathcal L_\infty^\star$ and $\mathcal L^\star$, satisfy
\begin{equation}
    \label{eq:cert}
    \frac{\mathcal L}{\sqrt{\Gamma}}
    \leq \mathcal L_\infty^\star
    =\frac{\widetilde{\mathcal L}^\star_\infty}{\sqrt M}
    \leq \mathcal L^\star \leq \mathcal L,
    \qquad\text{where}\quad
    \Gamma=\frac{M\max_s g_s}{\mathcal L}\ge 1.
\end{equation}
Furthermore, $a_s^2\leq\mathcal L_s g_s\leq\Gamma\mathcal L^2/M$ for every setting.
\end{theorem}

\textit{Proof of Theorem~\ref{thm:loss-certificate} and its extension, Theorem~\ref{thm:optimality}.} The shot-weighted average $g$-score follows
\begin{equation}
    \sum_s\frac{r_s}{M}g_s=\frac{1}{M}\sum_s r_s\sum_{l\in A_s}\frac{|\alpha_l|}{z_l^{3/2}} = \frac{1}{M}\sum_{l}\sum_s A_{ls}r_s \frac{|\alpha_l|}{z_l^{3/2}} = \frac{1}{M}\sum_l\frac{|\alpha_l|}{\sqrt{z_l}} = \frac{\mathcal{L}}{M},
\end{equation}
thus $\Gamma = M\max_s g_s / \mathcal{L} \ge 1$. To see how the first inequality in Eq.~\eqref{eq:cert} arises, consider any other allocation $\mathbf r'$ (taken to be real for now) with the same budget and positive hit counts $z_l'$. Use the relative contribution $p_l=h_l/\mathcal L = \frac{|\alpha_l|}{\sqrt{z_l}}/\mathcal{L}$ of each term to the present loss as a probability distribution. We then have
\begin{equation}
    \sum_l p_l\frac{z_l'}{z_l}
    =\frac{1}{\mathcal{L}} \sum_l\frac{|\alpha_l| z_l'}{z_l^{3/2}}=\frac{1}{\mathcal{L}}\sum_l\sum_{s}A_{ls}\frac{|\alpha_l|}{z_l^{3/2}}r_s'=\frac{1}{\mathcal L}\sum_s r_s' g_s
    \leq\frac{M\max_s g_s}{\mathcal L}=\Gamma .
\end{equation}
Since $x^{-1/2}$ is convex and decreasing for $x>0$, Jensen's inequality gives
\begin{equation}
    \frac{\mathcal L(\mathbf r')}{\mathcal L}
    =\sum_l p_l\left(\frac{z_l'}{z_l}\right)^{-1/2}
    \geq\left(\sum_l p_l\frac{z_l'}{z_l}\right)^{-1/2}
    \geq\frac{1}{\sqrt{\Gamma}} .
\end{equation}
Minimizing over real $\mathbf r'$ gives the desired result. Restricting $\mathbf r'$ to integer allocations can only increase the minimum. This proves Theorem~\ref{thm:loss-certificate}.

For the second claim, apply Cauchy--Schwarz within each setting,
\begin{equation}
    \label{eq:continuous-b-bound}
    a_s^2=\left(\sum_{l\in A_s}
    \sqrt{\frac{|\alpha_l|}{\sqrt{z_l}}}
    \sqrt{\frac{|\alpha_l|}{z_l^{3/2}}}\right)^2
    \leq \left(\sum_{l\in A_s}\frac{|\alpha_l|}{\sqrt{z_l}}\right)\cdot\left(\sum_{l\in A_s}\frac{|\alpha_l|}{z_l^{3/2}}\right)=\mathcal L_s g_s
    \leq\mathcal L\max_{s'} g_{s'}=\frac{\Gamma\mathcal L^2}{M}.
    \quad\square
\end{equation}
Given $a_s^2 \le \Gamma\mathcal{L}^2 / M$, we thus have an upper bound for $b:= 2\max_s a_s \le 2\sqrt{\frac{\Gamma}{M}}\mathcal{L}$. The same optimality certificate $\Gamma$ that controls suboptimality also provides an upper bound on how much each individual shot could perturb the sum.

\subsection{Theorem~\ref{thm:replication-informal}: Repeating a measurement strategy}
\label{app:repeat}
Equipped with an upper bound for $b$ informed by the certificate $\Gamma$, we now apply Proposition~\ref{lemma:informed-inconfidence-bound} to show a variance-informed error tail bound and its operational consequence, Theorem~\ref{thm:replication-informal}. It is stated that it suffices to repeat a fixed strategy $(U,\mathbf{r})$ for
\begin{equation}
    R = \left\lceil \frac{2\log(2/\delta)}{\epsilon^2} \left( \sigma_0^2 + \frac{2\epsilon\mathcal{L}}{3}\sqrt{\frac{\Gamma}{M}} \right)\right\rceil,
\end{equation}
times to reach a desired accuracy $\epsilon$ with probability at least $(1-\delta)$.

\textit{Proof of Theorem~\ref{thm:replication-informal}.} Let $\hat\nu^{(1)},\ldots,\hat\nu^{(R)}$ be the estimators obtained from $R$ independent repetitions of the same measurement strategy $(\mathcal{U},\mathbf{r})$, each with budget $M$. We consider their mean estimator
\begin{equation}
    \bar\nu_R = \frac{1}{R}\sum_{t=1}^R \hat\nu^{(t)},
\end{equation}
which remains an unbiased estimator of $\langle H\rangle_\rho$ and satisfies
\begin{equation}
    \mathrm{Var}_\rho[\bar\nu_R]
    = \frac{1}{R}\mathrm{Var}_\rho[\hat\nu]
    \le \frac{\sigma_0^2}{R}.
\end{equation}

Recall that the estimation error of each repetition can be decomposed into a sum of $M$ independent zero-mean random variables. Consequently, we may write
\begin{equation}
    \bar\nu_R-\langle H\rangle_\rho
    = \frac{1}{R}\sum_{t=1}^R
    \sum_{s=1}^K\sum_{r=1}^{r_s}
    \hat X_t^{(s,r)},
\end{equation}
where $\hat X_t^{(s,r)}$ denotes the centered contribution from the $r$th shot of setting $s$ in the $t$th repetition. For each of the $RM$ independent shots, Theorem~\ref{thm:optimality} gives
\begin{equation}
    \left|\frac{\hat X_t^{(s,r)}}{R}\right|
    \le \frac{2a_s}{R}
    \le \frac{2\mathcal L}{R}\sqrt{\frac{\Gamma}{M}}.
\end{equation}
Applying Proposition~\ref{lemma:informed-inconfidence-bound} at a threshold $0<u<\epsilon$ and letting $u\uparrow\epsilon$, we obtain
\begin{equation}
    \begin{aligned}
        \mathbb P\left[
        \left|\bar\nu_R-\langle H\rangle_\rho\right|
        \ge \epsilon
        \right] \le 2\exp\left(
        -\frac{\epsilon^2}{
        2\left(\dfrac{\sigma_0^2}{R}
        +\dfrac{2\epsilon\mathcal L}{3R}
        \sqrt{\dfrac{\Gamma}{M}}\right)}
        \right)= 2\exp\left(
        -\frac{R\epsilon^2}
        {2\sigma_0^2(1+\epsilon/C)}
        \right),
    \end{aligned}
\end{equation}
where we have defined
\begin{equation}
    C = \frac{3\sigma_0^2}{2\mathcal L}
    \sqrt{\frac{M}{\Gamma}}.
\end{equation}
Requiring the right-hand side to be at most $\delta$ yields
\begin{equation}
    R \ge
    \frac{2\sigma_0^2\log(2/\delta)}{\epsilon^2}
    \left(1+\frac{\epsilon}{C}\right).
\end{equation}
Taking the ceiling of the right-hand side therefore gives the desired number of repetitions. $\quad\square$

\section{Convex optimization and gradient-based strategy optimization}
\label{app:simplexflow}

In this Section, we provide a proof for Theorem~\ref{thm:hit-support} in the continuous optimization problem, and the pseudocode of \textit{SimplexFlow} implemented for integer strategy allocation for generic Hamiltonian under a given initialization.

\textit{Proof of Theorem~\ref{thm:hit-support}.} Since $\boldsymbol\zeta=A\boldsymbol\gamma$ is a linear map of the probability simplex $\Delta_\infty^\mathcal{U}$, the feasible set of hit fractions $\boldsymbol{\zeta}$ is convex. Moreover, $\sum_l|\alpha_l|/\sqrt{\zeta_l}$ is strictly convex in $\boldsymbol\zeta$. If there are two distinct optimal hit fractions, their average is also feasible and, by strict convexity, yields a strictly smaller loss, contradicting optimality. Hence, $\boldsymbol\zeta^\star$ is unique.

For the second statement, suppose an optimal allocation $\boldsymbol\gamma^\star$ has more than $L$ active settings. Denote the set of active settings by $S$ and the corresponding submatrix of $A$ by $A_S$. By rank-nullity, $\dim\ker A_S = |S| - \mathrm{rank} (A_S) \ge |S| - L > 0$, so there exists a nonzero vector $\mathbf v$ satisfying $A_S\mathbf v=0$. Furthermore, the KKT conditions indicate that $\widetilde g_s$ is equal among active settings, namely
\begin{equation}
    \mathbf w^\top A_S\propto \mathbf 1^\top,
    \qquad\text{with }w_l=\frac{|\alpha_l|}{(\zeta_l^\star)^{3/2}},
\end{equation}
where $\mathbf 1$ is an all-one vector of length $|S|$. This immediately implies $\mathbf 1^\top\mathbf v=0$, i.e., $\sum_{s\in S} v_s = 0$. Therefore, extending $\mathbf{v}$ by zeros on inactive settings, then vector of the form $\boldsymbol\gamma^\star + t\mathbf{v}$ preserves normalization and has $A(\boldsymbol\gamma^\star + t\mathbf{v}) = A\boldsymbol{\gamma}^\star = \boldsymbol{\zeta}^\star$. One can always find such $t$ that reduces the total active settings while preserving optimality of the loss. Repeating this procedure leaves at most $L$ active settings without changing the loss. $\quad\square$

\subsection{Integer steps in \textit{SimplexFlow}}

As described in the main text, \textit{SimplexFlow} is implemented as follows. We start from a measurement strategy with $r_s\geq1$ for each $U^{(s)}\in\mathcal U_0$ and $z_l\geq1$ for each $Q^{(l)}$. For simplicity, we identify $U^{(s)}$ with its index $s$ and denote by $A_s = \{l:A_{ls}=1\}$ the set of Pauli terms it hits.

\begingroup
\SetAlgoCaptionLayout{centerline}
\SetAlCapHSkip{0pt}
\SetAlgoNlRelativeSize{-1}
\SetKwInOut{Input}{Input}
\SetKwInOut{Output}{Output}
\SetKwFor{For}{for}{:}{}
\SetKwIF{If}{ElseIf}{Else}{if}{:}{else if}{else:}{}
\SetKw{Break}{break}
\smallskip
\begin{algorithm}[H]
    \Input{Initial shadow strategy $(\mathcal U_0,\mathbf r)$ with budget $M=\sum_s r_s$ shots, Hamiltonian $H=\sum_{l=1}^L\alpha_l Q^{(l)}$, mini-batch size $b$, shots transfer limit $\delta$ per epoch and maximum number of epochs $J$.}
    \Output{Final shadow strategy $(\mathcal U_{\rm active},\mathbf r)$.}
    \emph{Generate the adjacency matrix $A_{ls}=\delta_{Q^{(l)}\triangleright U^{(s)}}$ and compute the hit counts $\mathbf z=A\mathbf r$}\;
    \emph{Initialize $\mathcal U_{\rm active}\leftarrow\mathcal U_0$ and $\mathcal L\leftarrow\sum_l|\alpha_l|/\sqrt{z_l}$}\;
    \For{$t\leftarrow 1$ \KwTo $J$}{
        Take the next mini-batch $\mathcal B\subseteq\mathcal U_{\rm active}$ from the shuffled list\;
        Compute the local $g$-scores $\mathbf g_{\mathcal B}$, with elements $g_s=-2\,\partial\mathcal L/\partial r_s=\sum_{l\in A_s}|\alpha_l|/z_l^{3/2}$ for $s\in\mathcal B$\;
        $(\Delta\mathbf r,T)\leftarrow\mathtt{step\_advice}(\mathcal B,\mathbf g_{\mathcal B},\delta,\mathbf r,\mathbf z,A)$\;
        \lIf{$T=0$}{\Break}
        $\mathbf r\leftarrow\mathbf r+\Delta\mathbf r$, \quad $\mathbf z\leftarrow\mathbf z+A\Delta\mathbf r$, \quad $\mathcal L\leftarrow\sum_l|\alpha_l|/\sqrt{z_l}$\;
        Eliminate settings with $r_s=0$ from $\mathcal U_{\rm active}$\;
    }
    \caption{Generic gradient-based \textit{SimplexFlow}.}
    \label{alg:simplexflow}
\end{algorithm}
\smallskip
To generate the mini-batches, we randomly shuffle the active settings and divide them into batches of size $b$, merging an incomplete last batch with the preceding one whenever possible. We take one batch per epoch, starting from the end of the list, and reshuffle the remaining active settings upon exhausting the list.

Here, the function $\mathtt{step\_advice}$ is a gradient-based function that tells the mini-batch $\mathcal{B}$ how to redistribute its shots for the epoch, where $T$ is the proposed shots transfer. Specifically, it takes in the local $g$-scores $\mathbf g_{\mathcal B}$ and determines how the shots within $\mathcal{B}$ should be traded. Denote by $\bar g_{\mathcal B}$ the (unweighted) mean $g$-score within the mini-batch. We propose to take $d_s$ shots away from each setting with $g_s<\bar g_{\mathcal B}$ and assign $p_s$ shots to each setting with $g_s>\bar g_{\mathcal B}$. The proposed number of transfers is thus $T=\sum_s d_s=\sum_s p_s\leq\delta$.

The proposed donations satisfy $0\leq d_s\leq r_s$. Let $\mathcal Z$ contain the terms that would lose their last hit under the proposed update. We process these terms in turn, recording the shots restored to donors in $\mathbf c$, initially zero. For $l\in\mathcal Z$, we restore one shot only if $[A\mathbf c]_l=0$, choosing the first donor in the shuffled batch that hits $l$ and would otherwise lose all its shots.

\smallskip
\begin{algorithm}[H]
    \Input{Mini-batch $\mathcal B$ in shuffled order, local $g$-scores $\mathbf g_{\mathcal B}$, transfer limit $\delta$, $\mathbf r$, $\mathbf z$ and $A$.}
    \Output{Integer step $\Delta\mathbf r$ and proposed number of transfers $T$.}
    Compute the rescaled local gradient $w_s\leftarrow(g_s-\bar g_{\mathcal B})/\max_{u\in\mathcal B}g_u$ for $s\in\mathcal B$\;
    $\mathbf d\leftarrow\mathtt{alloc}\bigl(\min\{\delta,\sum_{s:w_s<0}r_s\},(-\mathbf w)_+,\mathbf r\bigr)$, \quad $T\leftarrow\sum_s d_s$\;
    $\mathbf p\leftarrow\mathtt{alloc}(T,\mathbf w_+)$, \quad $\mathbf c\leftarrow\mathbf0$\;
    $\mathcal Z\leftarrow \{l:z_l+[A(\mathbf p-\mathbf d)]_l=0\}$\;
    \For{$l\in\mathcal Z$}{
        {\lIf{$[A\mathbf c]_l>0$} {\textbf{continue}}}
        Take the first $s\in\mathcal B$ with $l\in A_s$ and $d_s=r_s$\;
        {$c_s\leftarrow 1$}\;
    }
    {$C\leftarrow\sum_{s\in\mathcal B}c_s$}\;
    {\lIf{$C>0$}{$\mathbf p\leftarrow \mathtt{alloc}(T-C,\mathbf w_+)$}}
    \Return{$(\mathbf p-\mathbf d+\mathbf c,T)$}\;
    \caption{The function $\mathtt{step\_advice}$.}
    \label{alg:step-advice}
\end{algorithm}
\smallskip
\endgroup

Here $x_+=\max\{x,0\}$ and we set $w_s=0$ outside $\mathcal B$. {The proposed number of transfers is $T=\sum_s d_s\le\min\{\delta,\sum_{s:w_s<0}r_s\}$. After restoring coverage, we redistribute the remaining $T-C$ shots among settings with above-average $g$-scores.} In the allocation function $\mathtt{alloc}(n,\mathbf w)$, we first assign $\lfloor nw_s/\sum_u w_u\rfloor$ shots to each setting of positive weight and distribute the remaining shots in decreasing order of the fractional parts. Specifically, we set $\mathtt{alloc}(0,\mathbf w)=\mathbf0$. When there is a third argument, e.g., $\mathtt{alloc}(n,\mathbf w, \mathbf r)$, we cap the cumulative allocation at $r_s$ and repeat the procedure for any excess to distribute. In each round we set $w_s$ to zero if that round alone assigns $r_s$ shots to $s$. We stop when all shots are assigned or a round assigns none.

{A single restored shot can cover several terms in $\mathcal Z$. Once a donor recovers a shot, every term it hits is covered, so it cannot be selected again. Thus $0\leq c_s\leq d_s$ and $C=\sum_s c_s\leq T$. Every recipient was active before the update and donates no shots, so reducing its proposed gain cannot uncover a term. The update therefore preserves coverage and the budget,
\begin{equation}
    \label{eq:budget-conservation}
    \sum_{s\in\mathcal B}\Delta r_s
    =(T-C)-T+C=0.
\end{equation}}
The simulations in Fig.~\ref{fig:simplexflow-relaxation} used an earlier coverage rule. For each term in the initial set $\mathcal Z$, this rule restored one shot to a donor that hit the term, even if a previous restoration had already covered it. The recipients then shared $(T-|\mathcal Z|)_+$ shots. The net change in the batch budget was therefore
\begin{equation}
    \sum_{s\in\mathcal B}\Delta r_s
    =(T-|\mathcal Z|)_+-T+|\mathcal Z|
    =(|\mathcal Z|-T)_+.
\end{equation}
The earlier rule preserved the budget only when $|\mathcal Z|\leq T$. This explains the excess of $10$ and $258$ shots in the two smallest proportional runs, respectively. For the returned allocation, Theorems~\ref{thm:loss-certificate} and~\ref{thm:replication-informal} apply at the actual budget $M=\sum_s r_s$.

\section{Additional numerical details}
\label{app:benchmarks}
In this section, we supplement additional details to the numerical results presented in the main text. Specifically, we distinguish between benchmarks based on mean absolute error (MAE) and root-mean-square (RMS) error.

\subsection{Shot counts for exact ground states}

For Table~\ref{tab:shots-methods-comparison}, we use the same molecular Hamiltonians and exact ground states $|\Psi_\mathrm{GS}\rangle$ for all four methods. The Hamiltonians of LiH, $\mathrm{BeH}_2$, $\mathrm{H}_2\mathrm{O}$ and $\mathrm{NH}_3$ act on 12, 14, 14 and 16 qubits, respectively, in the STO-3G basis with the Jordan--Wigner encoding. We restrict \textit{SimplexFlow} to QWC groups so that all methods use only product basis measurements. For a measurement budget $M$, we evaluate the empirical mean absolute energy error
\begin{equation}
    \epsilon_{\rm MAE}(M)
    = \frac{1}{R}\sum_{i=1}^{R}
    \left|\hat\nu^{(i)}-E_{\rm GS}\right|,
\end{equation}
where $E_{\rm GS}$ is the exact ground-state energy and $R$ is the number of independent repetitions. For \textit{SimplexFlow}, we use $R=50$ for LiH and $\mathrm{NH}_3$, and $R=200$ for $\mathrm{BeH}_2$ and $\mathrm{H}_2\mathrm{O}$.

Here, we model the dependence of the error on the shot budget by $\epsilon_{\rm MAE}(M)=AM^{-c}$, where both $A$ and $c$ are fitted parameters. The projected shot count for a target accuracy $\epsilon=1.6$~mHa is therefore
\begin{equation}
    M^\ast=\left(\frac{A}{\epsilon}\right)^{1/c}.
\end{equation}
For \textit{SimplexFlow}, we determine $A$ and $c$ by least-squares regression in logarithmic coordinates over six, eight, seven and six measurement budgets, respectively, in the order of Table~\ref{tab:shots-methods-comparison}. For ShadowGrouping~\cite{gresch_guaranteed_2025}, OGM~\cite{wu_overlapped_2023}, and AEQuO~\cite{shlosberg_adaptive_2023}, we compute $M^\ast$ using the empirical fitting coefficients $A$ and $c$ released alongside Ref.~\cite{gresch_guaranteed_2025}. These coefficients were obtained from finite-shot simulations of the three methods on the same molecular Hamiltonians and exact ground states. We adopt the mean absolute energy error as implemented in the accompanying benchmark code.

The projected shot counts are sensitive to the fitted exponent $c$, particularly when the target accuracy lies well beyond the simulated budgets. They should therefore be interpreted as estimates of the measurement cost.

\subsection{Measurement resources for molecular Hamiltonians}

\begin{table*}[b]
    \caption{\label{tab:measurement-resources} Measurement resources for 17 molecular Hamiltonians on Hartree--Fock (HF) states. All shot counts ($M$) are in millions. Here $n$ is the number of qubits, $L$ the number of nonidentity Pauli terms, and $W=\sum_{\ell=1}^{L}|\alpha_\ell|$. \protect{For each molecule and grouping rule, we report the budget $M$ and the number of active settings $|\mathcal U_{\rm act}|=|\{s:r_s>0\}|$ for the tested allocation that minimizes $M\operatorname{Var}_{\rm HF}[\hat\nu]$ within that molecule and grouping rule.} For a root-mean-square (RMS) error of $\epsilon=1.6$~mHa, the exact HF variance gives $M^\ast_{\rm RMS}=M\operatorname{Var}_{\rm HF}[\hat\nu]/\epsilon^2$. Assuming zero-mean Gaussian errors, we obtain $M^\ast_{\rm MAE}=(2/\pi)M^\ast_{\rm RMS}$ for a mean absolute error (MAE) of the same magnitude. The last three columns refer to GC and use $\sigma_0^2=\operatorname{Var}_{\rm HF}[\hat\nu]$ in Theorem~\ref{thm:replication-informal}.}
    \centering
    \footnotesize
    \setlength{\tabcolsep}{2.9pt}
    \renewcommand{\arraystretch}{1.10}

    \textit{(a) Small molecules}\par
    \smallskip
    \begin{ruledtabular}
        \begin{tabular}{lrrr rrrr rrrr rrr}
            & & & & \multicolumn{4}{c}{QWC} & \multicolumn{7}{c}{GC} \\
            \cline{5-8}\cline{9-15}
            System & $n$ & $L$ & $W$ (Ha) & $M$ & $M^\ast_{\rm RMS}$ & $M^\ast_{\rm MAE}$ & {$|\mathcal U_{\rm act}|$} & $M$ & $M^\ast_{\rm RMS}$ & $M^\ast_{\rm MAE}$ & {$|\mathcal U_{\rm act}|$} & $\Gamma$ & $C$ (mHa) & $\epsilon/C$ \\[2pt]
            \hline
            LiH        & 12 &      630 &  12.35 & 0.016 &   0.362 &   0.230 &     229 & 0.032 & 0.140 & 0.089 &      68 & 1.075 & 21.10 & 7.58\% \\
            BeH$_2$    & 14 &      665 &  21.60 & 0.512 &   1.369 &   0.872 &     253 & 0.032 & 0.352 & 0.224 &      69 & 1.027 & 30.50 & 5.25\% \\
            H$_2$O     & 14 &  1{,}085 &  71.89 & 0.512 &   4.248 &   2.704 &     509 & 0.064 & 1.347 & 0.857 &     190 & 1.015 & 36.78 & 4.35\% \\
            NH$_3$     & 16 &  3{,}056 &  66.15 & 1.024 &   8.542 &   5.438 & 1{,}466 & 0.128 & 2.048 & 1.304 &     408 & 1.215 & 41.43 & 3.86\% \\
            N$_2$      & 20 &  2{,}950 & 118.62 & 0.512 &  91.808 &  58.447 & 1{,}845 & 0.064 & 3.392 & 2.160 &     255 & 1.035 & 47.76 & 3.35\% \\
            C$_2$H$_2$ & 24 &  6{,}400 & 116.65 & 1.024 & 125.081 &  79.629 & 3{,}640 & 0.512 & 4.038 & 2.570 & 1{,}067 & 1.027 & 43.37 & 3.69\% \\
            CO$_2$     & 30 & 16{,}165 & 260.45 & 2.048 & 529.370 & 337.007 & 9{,}980 & 0.512 & 9.774 & 6.223 & 1{,}628 & 1.079 & 42.55 & 3.76\% \\
        \end{tabular}
    \end{ruledtabular}

    \medskip
    \textit{(b) Electrolyte components (GC only)}\par
    \smallskip
    \begin{ruledtabular}
        \begin{tabular}{lrrr rrrr rrr}
            System & $n$ & $L$ & $W$ (Ha) & $M$ & $M^\ast_{\rm RMS}$ & $M^\ast_{\rm MAE}$ & {$|\mathcal U_{\rm act}|$} & $\Gamma$ & $C$ (mHa) & $\epsilon/C$ \\[2pt]
            \hline
            LiBF$_4$        &  60 &     854{,}264 & 1{,}077.00 &  1.902136 &     120.373 &  76.632 & 12{,}805 &  5.433 & 16.22 &  9.86\% \\
            VC              &  64 & 1{,}178{,}988 & 1{,}068.11 &  6.543526 &     151.117 &  96.204 & 14{,}249 & 16.306 & 12.85 & 12.45\% \\
            LiClO$_4$       &  68 & 1{,}370{,}900 & 1{,}568.83 &  4.071990 &     206.536 & 131.485 & 14{,}838 & 20.607 &  9.98 & 16.03\% \\
            EC              &  68 & 1{,}739{,}154 & 1{,}323.65 &  5.956991 &     272.225 & 173.304 & 15{,}472 & 14.042 & 14.38 & 11.13\% \\
            DMC             &  72 & 2{,}024{,}496 & 1{,}311.79 &  8.489907 &     243.478 & 155.003 & 17{,}874 & 51.062 &  7.58 & 21.11\% \\
            C$_4$H$_8$O$_2$ &  76 & 2{,}675{,}802 & 1{,}635.99 &  7.039384 &     428.893 & 273.042 & 19{,}183 & 14.736 & 13.99 & 11.44\% \\
            PC              &  82 & 4{,}059{,}419 & 2{,}513.42 &  5.448189 &     819.934 & 521.986 & 17{,}721 & 12.011 & 14.61 & 10.95\% \\
            LiPF$_6$        &  88 & 4{,}220{,}930 & 2{,}827.24 &  4.532773 & 1{,}239.558 & 789.127 & 36{,}171 & 17.216 & 19.65 &  8.14\% \\
            PS              &  90 & 5{,}724{,}655 & 3{,}033.03 & 18.301782 & 1{,}093.425 & 696.096 & 21{,}458 & 17.101 & 14.75 & 10.85\% \\
            DEC             & 100 & 8{,}727{,}450 & 3{,}276.62 & 23.126879 & 1{,}269.164 & 807.975 & 23{,}406 & 45.837 &  7.23 & 22.14\% \\
        \end{tabular}
    \end{ruledtabular}
\end{table*}

For the HF benchmarks in Fig.~\ref{fig:precision}(c), the reference energy is $E_{\rm HF}=\langle\Psi_{\rm HF}|H|\Psi_{\rm HF}\rangle$. Let $\sigma_0^2=\operatorname{Var}_{\rm HF}[\hat\nu]$ for one run of a fixed $M$-shot allocation. Since the estimator is unbiased, the mean $\bar\nu_R$ of $R$ independent runs satisfies
\begin{equation}
    \epsilon_{\rm RMS}^{\rm HF}(R)
    :=\sqrt{\mathbb E_{\rm HF}
    [(\bar\nu_R-E_{\rm HF})^2]}
    =\frac{\sigma_0}{\sqrt R}
    \geq\mathbb E_{\rm HF}|\bar\nu_R-E_{\rm HF}|
    =:\epsilon_{\rm MAE}^{\rm HF}(R).
\end{equation}
For a target error $\epsilon$, proportional scaling gives the continuous shot projections
\begin{equation}
    M^\ast_{\rm RMS}=\frac{M\sigma_0^2}{\epsilon^2},
    \qquad
    M^\ast_{\rm MAE}=\frac{2}{\pi}M^\ast_{\rm RMS},
\end{equation}
where the second relation assumes centered Gaussian errors, for which $\epsilon_{\rm MAE}^{\rm HF}(R) =\sqrt{2/\pi}\,\epsilon_{\rm RMS}^{\rm HF}(R)$.

For $\epsilon>0$ and $0<\delta<1$, Theorem~\ref{thm:replication-informal} gives the sufficient shot budget
\begin{equation}
    M_{\rm suff}(\epsilon,\delta)
    =M\left\lceil
    \frac{2\sigma_0^2\log(2/\delta)}{\epsilon^2}
    \left(1+
    \frac{\epsilon}{C}\right)
    \right\rceil,
\end{equation}
where $M$ is the number of shots per run, and $C=\frac{3\sigma_0^2}{2\mathcal L}\sqrt{M/\Gamma}$ as in Theorem~\ref{thm:replication-informal}. Averaging $M_{\rm suff}/M$ independent estimates ensures an absolute error of at most $\epsilon$ relative to $E_{\rm HF}$ with probability at least $1-\delta$. This guarantee requires no Gaussian assumption. In the last three columns of Table~\ref{tab:measurement-resources} we report $\Gamma$, $C$, and $\epsilon/C$ for GC allocations. At $\epsilon=1.6$~mHa, the reported values of $\epsilon/C$ are below $23\%$, even for cases with $\Gamma$ near $50$. This ratio gives the size of the Bernstein correction relative to the leading variance term before rounding.

\begin{figure*}[h]
    \centering
    \includegraphics[width=\textwidth]{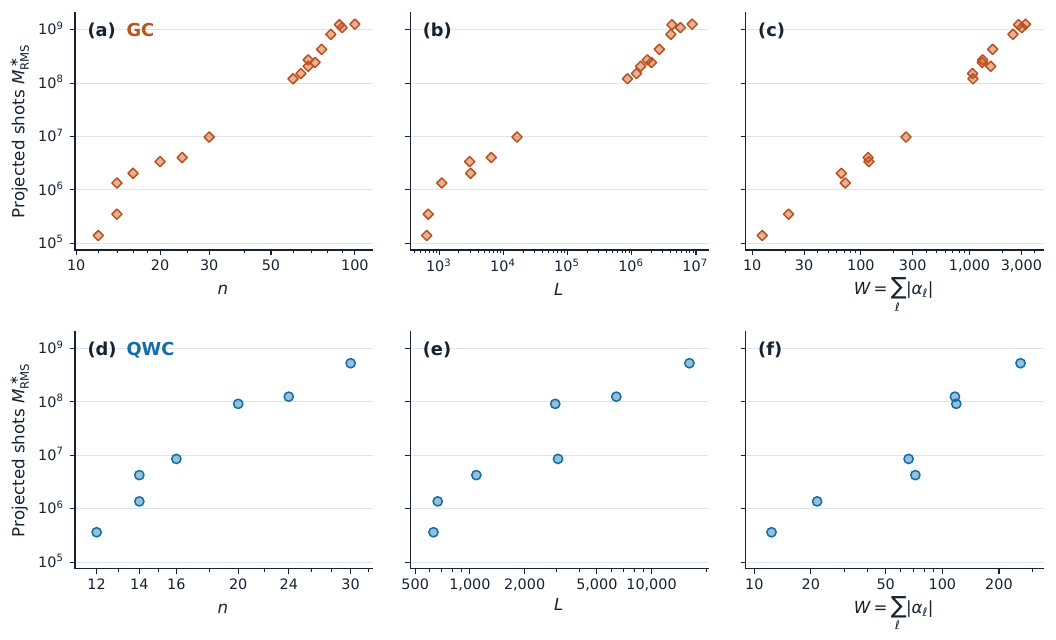}
    \caption{\label{fig:shot-scaling} Projected shot counts $M^\ast_{\mathrm{RMS}}$ for an RMS energy error of $\epsilon=1.6$~mHa on Hartree--Fock states. As in Fig.~\ref{fig:precision}(c), we report the smallest projected shot count among the \textit{SimplexFlow} allocations tested for each system and grouping. (a)--(c) GC for the seven small molecules and ten electrolyte components. (d)--(f) QWC for the seven small molecules. From left to right, the horizontal axes show the number of qubits $n$, the number of nonidentity Pauli terms $L$, and the sum of the absolute coefficients $W=\sum_{\ell=1}^{L}|\alpha_\ell|$ (in Ha). Both axes are logarithmic in all panels.}
\end{figure*}

In Fig.~\ref{fig:shot-scaling}, we display the projected shot counts $M^\ast_{\rm RMS}$ as functions of the number of qubits $n$, the number of Pauli terms $L$, and the sum of the absolute Pauli coefficients $W=\sum_l|\alpha_l|$.

\end{document}